\documentclass[twocolumn,english,amsart,showpacs,preprintnumbers,amsmath,amssymb,floatfix]{revtex4-2}
\usepackage{placeins}
\usepackage{tikz,xcolor}
\usepackage[colorlinks = true,
linkcolor = blue,
urlcolor  = blue,
citecolor = blue,
anchorcolor = blue]{hyperref}
\usepackage{graphicx}
\usepackage{lmodern}
\usepackage[T1]{fontenc}
\usetikzlibrary{shapes.geometric, arrows, positioning}

\usepackage{dblfloatfix} 
\definecolor{lime}{HTML}{A6CE39}
\DeclareRobustCommand{\orcidicon}{%
	\begin{tikzpicture}
		\draw[lime, fill=lime] (0,0)
		circle [radius=0.16]
		node[white] {{\fontfamily{qag}\selectfont \tiny ID}};
		\draw[white, fill=white] (-0.0625,0.095)
		circle [radius=0.007];
	\end{tikzpicture}
	\hspace{-2mm}
}

\foreach \x in {A, ..., Z}{%
	\expandafter\xdef\csname orcid\x\endcsname{\noexpand\href{https://orcid.org/\csname orcidauthor\x\endcsname}{\noexpand\orcidicon}}
}

\usepackage[latin9]{inputenc}
\usepackage{color}
\usepackage{array}
\usepackage{amstext}
\usepackage{esint}
\usepackage{rotating}
\usepackage{appendix}
\usepackage{float}

\usepackage[font=small,labelfont=bf]{caption}
\usepackage{ulem}

\usepackage{babel}
\allowdisplaybreaks

\begin{document}
	
	\title{A Comparative Study of Machine-Learning Models for the Proton Structure Function $F_2(x, Q^2)$ Using BCDMS Data}
	
	\author{Elham Astaraki$^{1}$\orcidE{}}
	\email{astaraki.elham@razi.ac.ir}
	\author{Fatemeh Arbabifar$^{2}$\orcidF{}}
	\email{F.Arbabifar@cfu.ac.ir}
	\author{Shahin Atashbar Tehrani$^{3}$\orcidB{}}
	\email{atashbart3@gmail.com}
	\affiliation {
		$^{(1)}$Department of Physics, Razi University, Kermanshah 67149, Iran\\
		$^{(2)}$Department of Physics Education, Farhangian University, P.O.Box 14665-889, Tehran, Iran.\\
		$^{(3)}$Department of Physics, Faculty of Nano and Bio Science and Technology, Persian Gulf University, 75169 Bushehr, Iran	}
	
	\date{\today}
	
	\begin{abstract}
		The proton structure function, $F_2(x,Q^2)$, is a fundamental observable in particle physics that provides insight into the internal partonic structure of the nucleon through deep inelastic scattering (DIS). In this study, we present a comparative evaluation of four machine-learning models---Gaussian Process Regression (GPR), Gradient Boosting (GBoost), Multilayer Perceptron (MLP), and Support Vector Regression (SVR)---for describing the proton structure function using high-precision experimental data from the BCDMS collaboration. The models are trained using an inverse-variance weighting scheme that accounts for both statistical and systematic experimental uncertainties. Their predictive performance is assessed on an independent held-out test set using several statistical metrics. The results show that GPR provides the best overall predictive performance, achieving a coefficient of determination of $R^2=0.9985$, a root mean square error of $\mathrm{RMSE}=0.0050$, a mean absolute error of $\mathrm{MAE}=0.0032$, and a chi-squared per test point of $\chi^2/N_{\mathrm{test}}=0.3572$. These results demonstrate the effectiveness of Gaussian Process Regression in describing the BCDMS measurements of the proton structure function and highlight the potential of machine-learning approaches for accurate phenomenological modeling of deep inelastic scattering data.
		
		\vspace{0.5em}
	\end{abstract}
	
	\maketitle
	\tableofcontents{}
	
	\section{INTRODUCTION}
	\label{sec:sec1}
	
	Understanding the partonic structure of the proton is one of the central objectives of quantum chromodynamics (QCD). Deep inelastic scattering (DIS) experiments provide essential information about the internal structure of the proton through measurements of the structure function $F_2^p(x,Q^2)$, which reflects the contributions of quarks and gluons over different kinematic regions. The dependence of structure functions on the squared four-momentum transfer $Q^2$ is conventionally described within perturbative QCD using the Dokshitzer--Gribov--Lipatov--Altarelli--Parisi (DGLAP) evolution equations~\cite{Dokshitzer:1977sg,Gribov:1972ri,Lipatov:1974qm,Altarelli:1977zs}. These equations provide the theoretical foundation for studying the scale dependence of parton distribution functions (PDFs) and have played a fundamental role in global QCD analyses. Nevertheless, their numerical implementation, together with the extraction of PDFs, generally involves theoretical assumptions, parametrization choices, and computationally demanding fitting procedures.
	
	In recent years, machine learning (ML) has emerged as a powerful approach for modeling complex nonlinear relationships in scientific research. Its applications in theoretical and experimental high-energy physics have expanded considerably, as discussed in the Community White Paper~\cite{Albertsson:2018maf} and comprehensive review~\cite{Radovic:2018dip}. Unlike conventional fitting procedures that are often restricted to predefined functional forms, ML algorithms can learn nonlinear patterns directly from experimental data and provide flexible representations of complex dependencies. These capabilities have motivated their application to a wide range of problems in particle physics, including searches for exotic particles and Higgs boson analyses~\cite{Baldi:2014kfa}, and investigations of lattice QCD~\cite{Dawid:2022fga,Shanahan:2018vcv}.
	
	The application of machine learning to the determination of parton distributions and structure functions has also attracted considerable attention. In particular, neural-network-based approaches and data-driven parametrizations have demonstrated the potential to describe DIS observables while reducing dependence on restrictive functional assumptions~\cite{ref13}. Among these developments, the methodology introduced by the NNPDF Collaboration~\cite{Ball:2021leu,Ball:2014uwa,ref14} has achieved considerable success in extracting unpolarized and polarized parton distribution functions (PDFs), together with statistically controlled uncertainty estimates. In the standard NNPDF framework, the PDFs are parametrized at an initial scale $Q_0^2$ and evolved to higher scales through the DGLAP equations. The corresponding theoretical predictions, calculated within perturbative QCD, are then compared with experimental observables to determine the underlying partonic distributions.
	
	The objective of the present study is complementary to the PDF extraction framework. Rather than determining the underlying partonic densities through perturbative QCD evolution and convolutions, we investigate the direct reconstruction of the observable proton structure function $F_2^p(x,Q^2)$ in the physical kinematic plane. This approach focuses on the predictive capability of machine-learning algorithms to describe the measured structure function without explicitly solving the DGLAP evolution equations. It should therefore be regarded as a complementary data-driven approach to the conventional QCD-based extraction of PDFs, rather than a replacement for it.
	
	In this work, we perform a systematic comparative study of four machine-learning regression algorithms: Gaussian Process Regression (GPR), Gradient Boosting (GBoost), Multilayer Perceptron (MLP), and Support Vector Regression (SVR). These methods represent different modeling strategies, including kernel-based probabilistic regression, ensemble tree-based learning, neural-network architectures, and kernel-based support vector methods. Their comparison provides an opportunity to investigate how different learning paradigms describe nonlinear dependencies in experimental data and how their predictive performances vary across the measured kinematic region.
	
	The models are trained and evaluated using the high-precision BCDMS experimental data~\cite{BCDMS:1989qop}. To account for the different precision levels of the experimental measurements, an inverse-variance weighting scheme incorporating statistical and systematic uncertainties is employed during the training procedure. The predictive performance of each algorithm is assessed using several statistical measures, including the coefficient of determination ($R^2$), mean absolute error (MAE), root mean square error (RMSE), and chi-squared per test point. An independent test dataset is used to evaluate the generalization performance of the trained models and to provide a consistent basis for comparing their predictive capabilities.
	
	The comparative analysis allows us to examine the relative strengths and limitations of the four algorithms in reconstructing the proton structure function. Particular attention is given to the accuracy of the predictions, their consistency with experimental measurements, and the behavior of the models across the available kinematic domain. The results indicate that Gaussian Process Regression provides the best overall performance among the investigated methods, demonstrating its potential as an effective approach for data-driven modeling of the proton structure function.
	
	The remainder of this paper is structured as follows. In Sec.~\ref{sec2}, we describe the BCDMS measurements, the kinematic coverage, and the coordinate-grouped train--test splitting protocol. 
	Section~\ref{sec3} introduces the four machine-learning regression models, their uncertainty-weighting schemes, and the statistical evaluation metrics. 
	The test-set performance, parity comparisons, and residual pull diagnostics are presented in Sec.~\ref{sec4}. 
	Section~\ref{sec5} examines the kinematic projections in $Q^2$ across fixed Bjorken-$x$ bins and discusses the reconstructed scaling violations alongside smoothness considerations. 
	Finally, Sec.~\ref{sec6} summarizes our principal findings and outlines perspectives for future phenomenological studies.
	
	\section{Data and Preprocessing}
	\label{sec2}
	
	\subsection{BCDMS Measurements}
	
	We use 351 measurements of the unpolarized proton structure function $F_2^p(x,Q^2)$ from the BCDMS muon--proton deep-inelastic scattering experiment~\cite{BCDMS:1989qop}. The measurements span
	$0.07 \leq x \leq 0.75$ and $7.5 \leq Q^2 \leq 230.0\,\mathrm{GeV}^2$.
	These limits describe the full sample. The range of $Q^2$ covered by the measurements varies across the individual $x$ bins.
	
	Each observation consists of the kinematic coordinates
	$(x_i,Q_i^2)$, the measured value $F_{2,i}^{\mathrm{exp}}$, and
	its pointwise experimental uncertainty $\sigma_i^{\mathrm{exp}}$.
	The latter combines the statistical and systematic contributions
	in quadrature,
	\begin{equation}
		\sigma_i^{\mathrm{exp}} =
		\sqrt{(\sigma_i^{\mathrm{stat}})^2 +
			(\sigma_i^{\mathrm{syst}})^2}.
		\label{eq:total_error}
	\end{equation}
	The analysis uses these pointwise uncertainties. Correlations
	between measurements arising from shared systematic effects are
	outside the diagonal treatment used here.
	
	\subsection{Coordinate-Grouped Split and Feature Scaling}
	
	We divide the 351 measurements into a training set of 280
	observations and a held-out test set of 71 observations. The
	split is performed by grouping measurements that share the same
	$(x,Q^2)$ pair and assigning each group to a single partition.
	Grouping prevents the same kinematic coordinates from appearing
	in both sets, while allowing the test set to probe predictions
	at withheld coordinates within the BCDMS coverage. All four
	regressors are evaluated on the same held-out sample.
	
	The two input features, $x$ and $Q^2$, are standardized using
	\begin{equation}
		\widetilde{z}_i =
		\frac{z_i-\mu_{z,\mathrm{train}}}{s_{z,\mathrm{train}}},
		\qquad z \in \{x,Q^2\},
		\label{eq:feature_scaling}
	\end{equation}
	where $\mu_{z,\mathrm{train}}$ and $s_{z,\mathrm{train}}$ are the
	mean and standard deviation of feature $z$ in the training set.
	The same transformation is applied to the test inputs. Both
	partitions consist exclusively of experimental observations,
	with no synthetic points or data augmentation.
	
	\section{Regression Models and Evaluation Metrics}
	\label{sec3}
	
	Each regressor maps the standardized kinematic inputs
	$\mathbf{u}_i=(\widetilde{x}_i,\widetilde{Q^2}_i)$ to a prediction
	$\widehat{F}_{2,i}$ for the measured structure function.
	The inverse-variance weight associated with observation $i$ is
	\begin{equation}
		w_i = \frac{1}{(\sigma_i^{\mathrm{exp}})^2}.
		\label{eq:physics_weights}
	\end{equation}
	In a weighted loss, this choice gives more influence to
	measurements with smaller experimental uncertainties. In GPR,
	the corresponding information enters through the observation
	noise covariance.
	
	\subsection{Gaussian Process Regression}
	
	Gaussian Process Regression (GPR) treats the underlying
	structure function as a smooth latent function. The covariance
	kernel implemented in this work is a Mat\'ern kernel with
	$\nu=5/2$, multiplied by a constant amplitude and supplemented
	by a white-noise component:
	\begin{equation}
		k(\mathbf{u},\mathbf{u}')
		= \sigma_f^2
		\left(1+\frac{\sqrt{5}\,r}{\ell}
		+\frac{5r^2}{3\ell^2}\right)
		\exp\!\left(-\frac{\sqrt{5}\,r}{\ell}\right)
		+ \sigma_{\mathrm{w}}^2\delta_{\mathbf{u},\mathbf{u}'},
		\label{eq:gpr_matern}
	\end{equation}
	where $r=\lVert\mathbf{u}-\mathbf{u}'\rVert$, $\ell$ is the
	characteristic length scale in the standardized input space,
	and $\sigma_f^2$ is the signal variance. The training covariance
	also includes the point-dependent experimental uncertainties:
	\begin{equation}
		\mathbf{K}_{\mathrm{obs}}
		= \mathbf{K}_{\mathrm{Mat}}
		+ \operatorname{diag}\!\bigl[(\sigma_i^{\mathrm{exp}})^2\bigr],
		\label{eq:gpr_covariance}
	\end{equation}
	where $\mathbf{K}_{\mathrm{Mat}}$ includes the Mat\'ern covariance
	and the white-noise contribution. The experimental term allows
	the noise variance to vary from point to point. The GPR posterior
	mean is used as the point prediction in the test-set comparison.
	
	\subsection{Gradient Boosting}
	
	Gradient Boosting (GBoost) builds the prediction by adding
	regression trees sequentially. Each new tree is fitted to the
	negative gradient of the loss from the current ensemble. For
	the weighted squared-error objective, the loss is proportional to
	\begin{equation}
		\mathcal{L}_{\mathrm{GBoost}} =
		\sum_{i=1}^{N_{\mathrm{train}}}
		w_i\bigl(F_{2,i}^{\mathrm{exp}}-\widehat{F}_{2,i}\bigr)^2.
	\end{equation}
	The resulting ensemble can capture nonlinear dependence on
	$x$ and $Q^2$. Its predictions are piecewise constant because
	each tree assigns a constant value to the observations in a
	given terminal region.
	
	\subsection{Multilayer Perceptron}
	
	The Multilayer Perceptron (MLP) is a feed-forward neural network
	with two kinematic inputs and a scalar output for $F_2^p$.
	Its hidden layers apply nonlinear transformations that allow
	the network to describe changes in the $Q^2$ dependence across
	$x$. At the level of the loss function, inverse-variance
	weighting corresponds to the weighted mean squared error
	\begin{equation}
		\mathcal{L}_{\mathrm{WMSE}} =
		\frac{\sum_{i=1}^{N_{\mathrm{train}}} w_i
			\bigl(F_{2,i}^{\mathrm{exp}}-\widehat{F}_{2,i}\bigr)^2}
		{\sum_{i=1}^{N_{\mathrm{train}}}w_i}.
		\label{eq:mlp_wmse}
	\end{equation}
	
	\subsection{Support Vector Regression}
	
	Support Vector Regression (SVR) uses a kernel representation to
	model the nonlinear dependence of $F_2^p$ on the kinematic
	inputs. Its loss includes an $\varepsilon$-insensitive interval.
	A residual within this interval contributes zero to the data-fit
	term. Outside the interval, the loss increases linearly with
	the excess residual magnitude. With observation weights, the
	optimization objective takes the form
	\begin{align}
		\mathcal{L}_{\mathrm{SVR}} ={}&
		\frac{1}{2}\lVert\boldsymbol{\beta}\rVert^2
		\notag\\
		&+ C\sum_{i=1}^{N_{\mathrm{train}}} w_i
		\max\!\bigl(0,\lvert F_{2,i}^{\mathrm{exp}}
		-\widehat{F}_{2,i}\rvert-\varepsilon\bigr),
		\label{eq:svr_weighted_loss}
	\end{align}
	where $\boldsymbol{\beta}$ is the coefficient vector in the
	kernel-induced feature space. The parameter $C$ controls the
	trade-off between regularization and deviations outside the
	$\varepsilon$ interval.
	
	\subsection{Test-Set Evaluation}
	
	For the 71 test measurements, we define the residual as
	$r_i=F_{2,i}^{\mathrm{exp}}-\widehat{F}_{2,i}$. We summarize
	predictive performance using three unweighted metrics,
	\begin{align}
		R^2 &= 1 -
		\frac{\sum_{i=1}^{N_{\mathrm{test}}}r_i^2}
		{\sum_{i=1}^{N_{\mathrm{test}}}
			(F_{2,i}^{\mathrm{exp}}-\overline{F}_{2,\mathrm{test}})^2},
		\label{eq:r2_test}\\
		\mathrm{MAE} &= \frac{1}{N_{\mathrm{test}}}
		\sum_{i=1}^{N_{\mathrm{test}}}|r_i|,
		\label{eq:mae_test}\\
		\mathrm{RMSE} &= \sqrt{\frac{1}{N_{\mathrm{test}}}
			\sum_{i=1}^{N_{\mathrm{test}}}r_i^2},
		\label{eq:rmse_test}
	\end{align}
	where $\overline{F}_{2,\mathrm{test}}$ is the mean of the
	measured test values. The MAE describes the average absolute
	error, while the RMSE gives more influence to larger deviations.
	
	We also report the diagonal chi-squared per test point,
	\begin{equation}
		\frac{\chi^2}{N_{\mathrm{test}}} =
		\frac{1}{N_{\mathrm{test}}}
		\sum_{i=1}^{N_{\mathrm{test}}}
		\left(\frac{r_i}{\sigma_i^{\mathrm{exp}}}\right)^2.
		\label{eq:chi2_def}
	\end{equation}
	This quantity is the mean squared pull under the sign
	convention in Eq.~\eqref{eq:pull_definition}. The denominator
	is the number of held-out measurements. The statistic uses
	the reported pointwise experimental uncertainties and allows
	us to compare the size of the residuals with the precision of
	the corresponding measurements.
	
	\subsection{Model Specifications and Uncertainty Incorporation}
	To ensure full reproducibility, the structural hyperparameters and optimization protocols for each model, implemented via the \texttt{scikit-learn} library~\cite{ref15}, are summarized below:
	\begin{itemize}
		\item \textbf{Gaussian Process Regression (GPR):} An ensemble of 10 independent models is employed with a composite kernel defined by a Constant kernel multiplied by a Mat\'ern kernel ($\nu = 2.5$) plus a White noise kernel. The initial isotropic length-scales are set to $(1.0, 1.0)$ with bounds $[10^{-2}, 10^{2}]$. Pointwise experimental uncertainties are incorporated directly into the noise variance matrix through $\alpha_i = (\sigma_i^{\mathrm{exp}})^2$, with $n_{\mathrm{restarts\_optimizer}} = 2$ to mitigate local minima.
		\item \textbf{Gradient Boosting (GBoost):} An ensemble of 10 regressors is constructed using 120 estimators, a learning rate $\eta = 0.08$, a maximum tree depth of 4, and a stochastic subsampling ratio of 0.85. Inverse-variance weights $w_i = 1/(\sigma_i^{\mathrm{exp}})^2$ are passed directly via the objective loss function (\texttt{sample\_weight}) without rescaling.
		\item \textbf{Multilayer Perceptron (MLP):} Composed of 10 distinct neural network initializations, each possessing a fully connected architecture with two hidden layers of 64 units each and ReLU activations. Optimization is performed using Adam ($\text{learning rate} = 10^{-3}$, batch size of 32, maximum 1000 epochs) subject to an $L_2$ regularization penalty $\alpha = 10^{-4}$.
		\item \textbf{Support Vector Regression (SVR):} An ensemble of 5 models trained on bootstrap resamples of the training set with replacement. A Radial Basis Function (RBF) kernel is adopted with regularization parameter $C = 10.0$, error tolerance $\varepsilon = 0.01$, and kernel scale parameter $\gamma = \text{`scale'}$. The training directly incorporates unnormalized inverse-variance sample weights $w_i$, yielding effective point-dependent regularization penalties $C_i = C \cdot w_i$.
	\end{itemize}
	
	It is worth emphasizing the methodological difference in error handling: while GPR incorporates the experimental uncertainties rigorously into the covariance prior (observational noise $\alpha$), the tree and network architectures utilize them as sample loss weights, which inherently affects the effective regularization balance.
	
	\section{Test-Set Results and Model Diagnostics}
	\label{sec4}
	
	\subsection{Predictive Performance}
	
	The analysis uses 351 BCDMS measurements, with 280 assigned to training and 71 to testing. The metrics below describe predictions at withheld points in the region sampled by BCDMS. Nearby training and test points can provide similar kinematic information, so the scores primarily characterize interpolation within the measured region. Predictions outside that region require a separate test.
	To visually synthesize the comparative performance across all evaluated architectures, Fig.~\ref{fig:four_model_comparison} displays the four key statistical metrics side by side. This graphical overview highlights the relative trade-offs among the regressors: while unweighted global indices such as $R^2$ remain uniformly high ($\gtrsim 0.997$) due to the dominant bulk behavior of the structure function, error-weighted measures such as $\chi^2/N_{\mathrm{test}}$ reveal pronounced differences in handling 
	experimental uncertainties, particularly isolating the divergent behavior of SVR from the probabilistic and neural approaches.
	
	\begin{table}[tbp]
		\centering
		\caption{Reported performance on the BCDMS test sample
			($N_{\mathrm{test}}=71$). The $R^2$, MAE, and RMSE are
			unweighted. The final column gives the diagonal $\chi^2$
			per test point.}
		\label{tab:model_comparison}
		\begin{ruledtabular}
			\begin{tabular}{lcccc}
				Model & $R^2$ & MAE & RMSE & $\chi^2/N_{\mathrm{test}}$ \\
				\hline
				GPR    & 0.9985 & 0.0032 & 0.0050 & 0.3572 \\
				GBoost & 0.9982 & 0.0036 & 0.0054 & 0.4921 \\
				MLP    & 0.9983 & 0.0039 & 0.0053 & 0.9610 \\
				SVR    & 0.9973 & 0.0053 & 0.0066 & 5.3241 \\
			\end{tabular}
		\end{ruledtabular}
	\end{table}
	
	The statistical evaluation reported in Table~\ref{tab:model_comparison} relies on pointwise experimental uncertainties combined in quadrature, $\sigma_i = \sqrt{\sigma_{\mathrm{stat},i}^2 + \sigma_{\mathrm{syst},i}^2}$. It should be noted that this corresponds to a diagonal error approximation that neglects off-diagonal systematic correlations across kinematic bins. Consequently, the reduced $\chi^2/N_{\mathrm{test}}$ values serve as a diagnostic indicator of pointwise deviation rather than a full experimental covariance test.
	While GPR achieves the lowest unweighted absolute errors ($R^2 = 0.9985$, $\mathrm{RMSE} = 0.0050$) and a sub-unity $\chi^2/N_{\mathrm{test}} = 0.357$, this does not imply overconfidence or under-dispersion, as model uncertainty is decoupled from the raw residuals in this metric. Concurrently, the MLP ensemble yields a pull standard deviation closest to unity, reflecting excellent alignment with experimental statistical margins despite slightly larger absolute dispersion.
	
	\IfFileExists{Model_Comparison_Pure_Plot_Final.png}{%
		\begin{figure*}[t]
			\centering
			\includegraphics[width=0.90\textwidth]{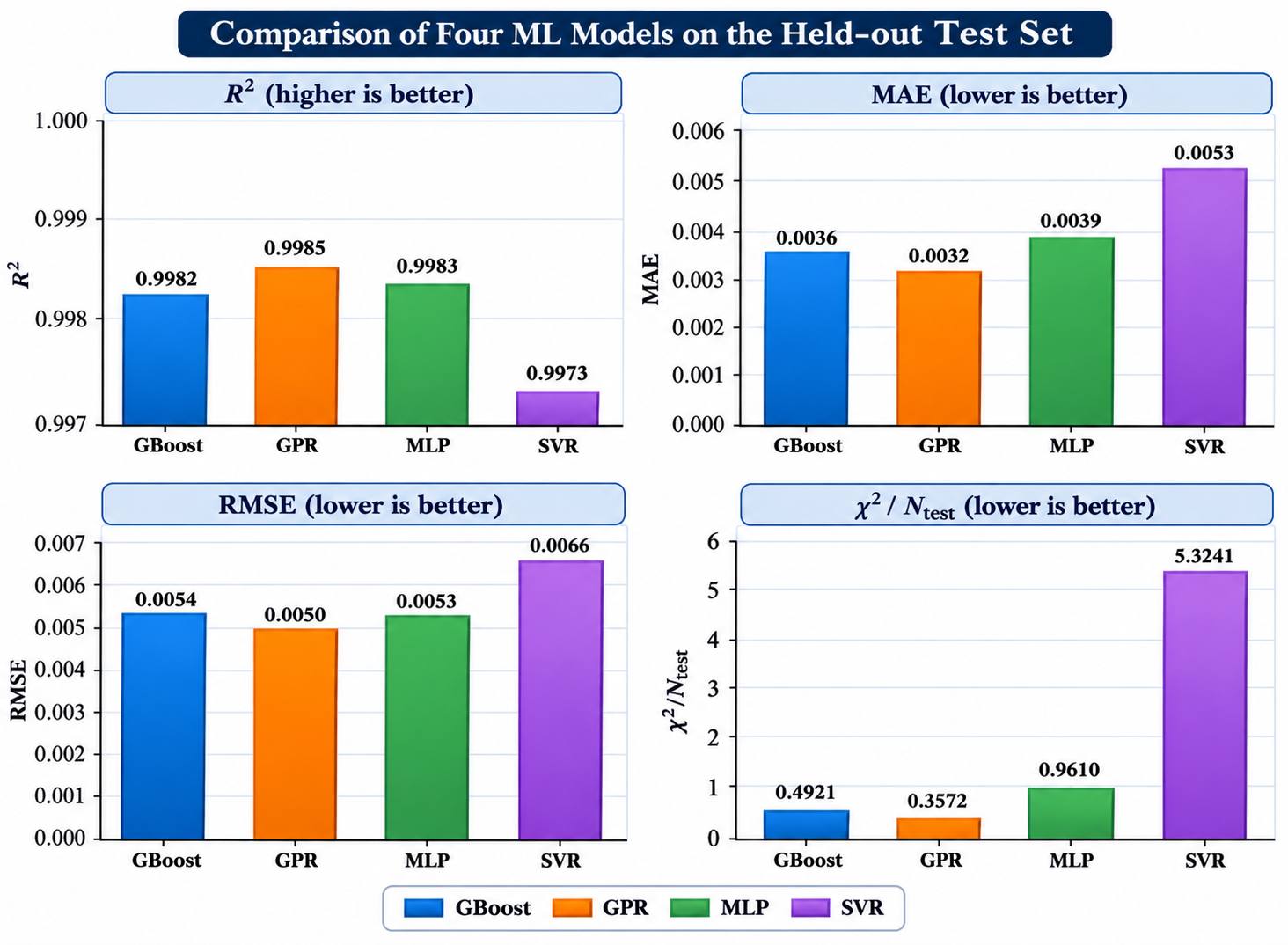}
			\caption{Comparison of the four regressors using $R^2$, MAE,
				RMSE, and the diagonal $\chi^2$ per test point.}
			\label{fig:four_model_comparison}
		\end{figure*}
	}{}
	
	\paragraph{Comparison of the four models.}
	All four regressors account for most of the observed variation in $F_2^p$, with $R^2>0.997$ in every case. GPR has the highest $R^2$ and the smallest MAE and RMSE in Table~\ref{tab:model_comparison}.
	The ordering of GBoost and MLP depends on the metric. GBoost has the smaller mean absolute error ($0.0036$ versus $0.0039$), while MLP has the smaller root-mean-square error ($0.0053$ versus $0.0054$). This reversal is possible because the RMSE gives larger residuals more influence. The difference of $0.0001$ between their
	reported RMSE values is descriptive of this split.
	
	The separation is greater when the residuals are scaled by the experimental uncertainties. The SVR RMSE is $0.0016$ above that of GPR, whereas its diagonal $\chi^2$ per test point is about 15 times larger. For a given absolute residual, a measurement with a smaller $\sigma_i^{\mathrm{exp}}$ contributes more to this
	statistic. Consequently, the high SVR $R^2$ can coexist with substantial deviations on the scale of the quoted errors. The local diagnostics below address where these deviations occur.
	
	\subsection{Kinematic Coverage}
	
	\begin{figure*}[tbp]
		\centering
		\includegraphics[width=0.96\textwidth]{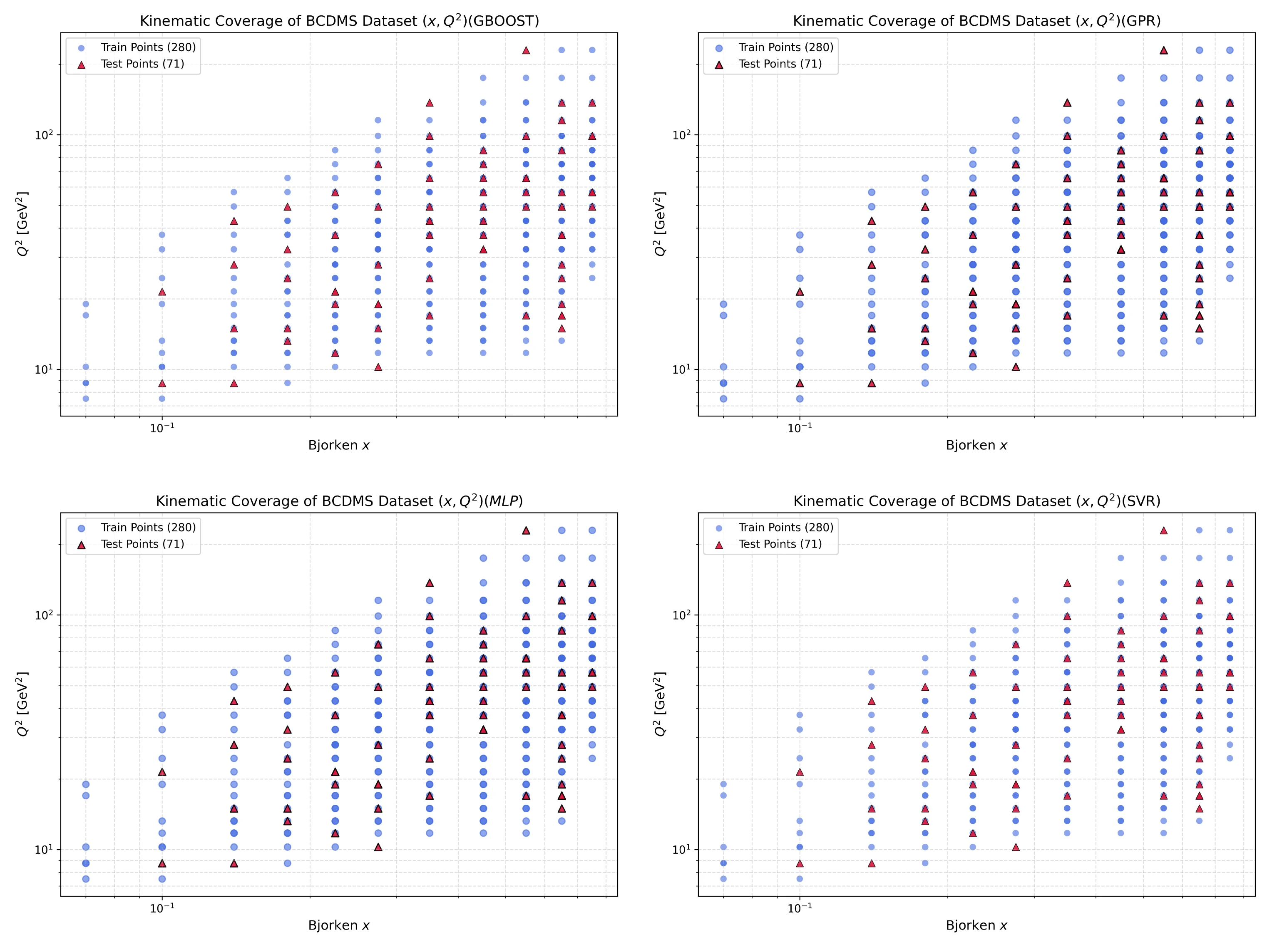}
		\caption{Kinematic coverage of the BCDMS measurements in
			Bjorken $x$ and squared momentum transfer $Q^2$ for GPR,
			GBoost, MLP, and SVR. The markers distinguish training and
			test measurements in each panel.}
		\label{fig:combined_coverage}
	\end{figure*}
	
	The columns of points in Fig.~\ref{fig:combined_coverage} reflect
	the discrete values of Bjorken $x$ in the BCDMS dataset. Each
	column spans its own $Q^2$ interval. In fixed-target DIS,
	$Q^2=2MExy$, where $M$ is the proton mass, $E$ is the incident
	lepton energy, and $y$ is the inelasticity in the target rest
	frame. The beam energies, experimental acceptance, and event
	selection therefore shape the region populated by the data.
	The global limits of $Q^2$ alone give little information about
	the range available for tracing the scale dependence at a
	particular $x$.
	
	The relative positions of the training and test markers show
	where the held-out predictions are supported by nearby
	measurements. A test point bracketed by training measurements
	in $Q^2$ within the same $x$ bin provides a local interpolation
	check. At the end of a bin, the fit can depend more strongly on
	how the regressor connects measurements across $x$ and $Q^2$.
	This distinction matters when comparing residuals across the
	kinematic plane, since a sparsely populated interval provides
	less evidence about a local trend than a densely sampled one.
	
	\subsection{Parity Plots and Pull Distributions}
	
	For test measurement $i$, we define the signed pull as
	\begin{equation}
		p_i = \frac{F_{2,i}^{\mathrm{exp}}-\widehat{F}_{2,i}}
		{\sigma_i^{\mathrm{exp}}}.
		\label{eq:pull_definition}
	\end{equation}
	Negative pulls indicate overprediction and positive pulls indicate
	underprediction. The diagonal $\chi^2/N_{\mathrm{test}}$ is the
	mean of $p_i^2$, and its square root is the pull RMS. These
	quantities use the reported pointwise experimental errors.
	
	\begin{figure*}[tbp]
		\centering
		\includegraphics[width=0.96\textwidth]{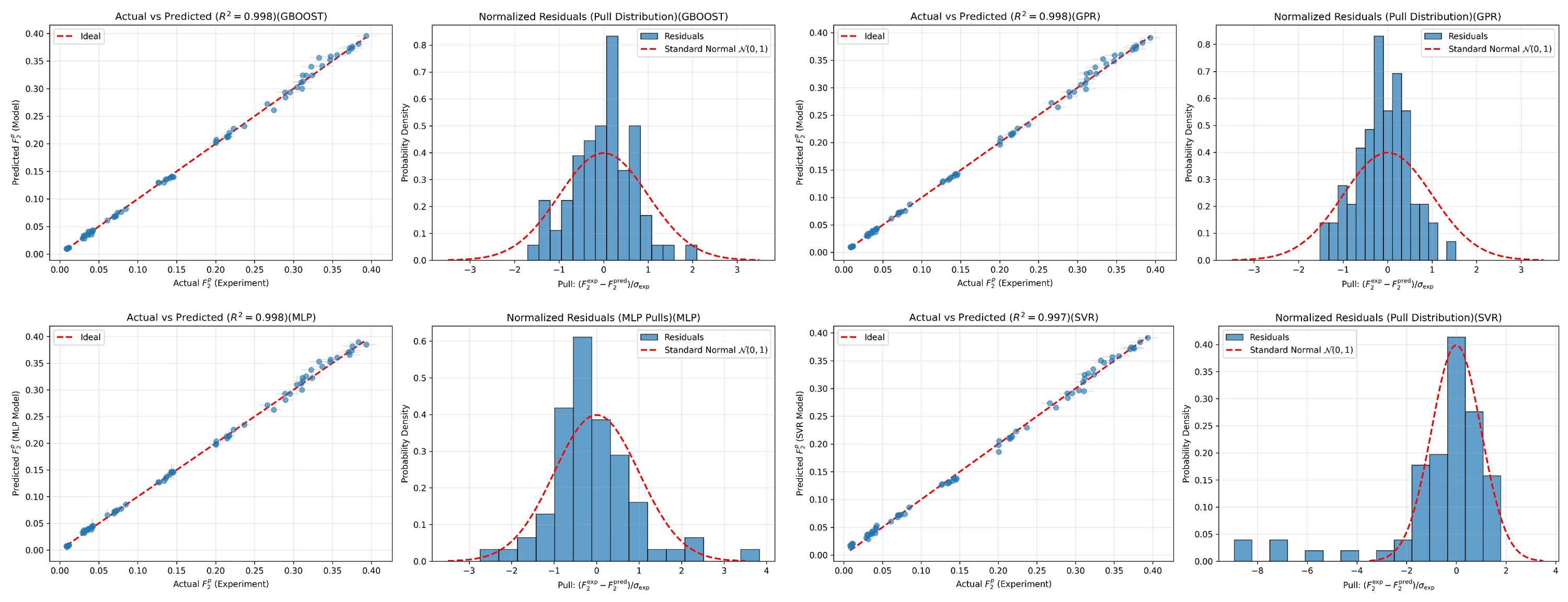}
		\caption{Parity plots and signed-pull distributions for GPR,
			GBoost, MLP, and SVR on the BCDMS test sample. The parity
			plots compare model predictions with measured $F_2^p$ values.
			The pull distributions express the same residuals in units of
			the corresponding pointwise experimental uncertainties.}
		\label{fig:combined_evaluation_pulls}
	\end{figure*}
	
	\paragraph{Agreement in the parity panels.}
	The equality line in Fig.~\ref{fig:combined_evaluation_pulls}
	represents $\widehat{F}_2=F_2^{\mathrm{exp}}$. The broad alignment
	expected from the high $R^2$ values reflects the ability of all
	four models to follow the overall variation of the structure
	function. GPR has the smallest absolute residual scale by both
	MAE and RMSE. GBoost and MLP give similar aggregate parity
	scores, so their comparison depends on how the residuals are
	summarized. SVR illustrates the limitation of the parity view:
	a residual can appear small on the full $F_2^p$ axis and still
	be large compared with the uncertainty of that measurement.
	
	\paragraph{Scale and sign of the pulls.}
	The reported mean pulls for GPR and GBoost are $+0.0436$ and
	$-0.0021$, respectively. Their pull RMS values of $0.598$ and
	$0.702$ show that their residuals, in the RMS sense, are smaller
	than the quoted experimental errors on this sample. A mean
	near zero can also result from cancellation between different
	kinematic regions. The MLP pull RMS is $0.980$, closest to unity
	among the four models. This establishes agreement of its second
	moment with the experimental-error scale. Distributional shape,
	local bias, and interval coverage require separate evidence.
	
	For SVR, the mean pull is $-0.6922$ and the pull RMS is $2.307$.
	The negative mean indicates an average tendency toward
	overprediction in uncertainty-normalized units. The RMS is much
	larger than the magnitude of the mean, so a single average
	shift accounts for only part of the discrepancy. A standard
	normal curve, where displayed, serves as a reference for the
	pull histogram. Its interpretation as a calibration benchmark
	would require assumptions about correlated experimental errors
	and the uncertainty of the predictions.
	
	\subsection{Residuals across Kinematics and Predicted Magnitude}
	
	\begin{figure*}[tbp]
		\centering
		\includegraphics[width=0.96\textwidth]{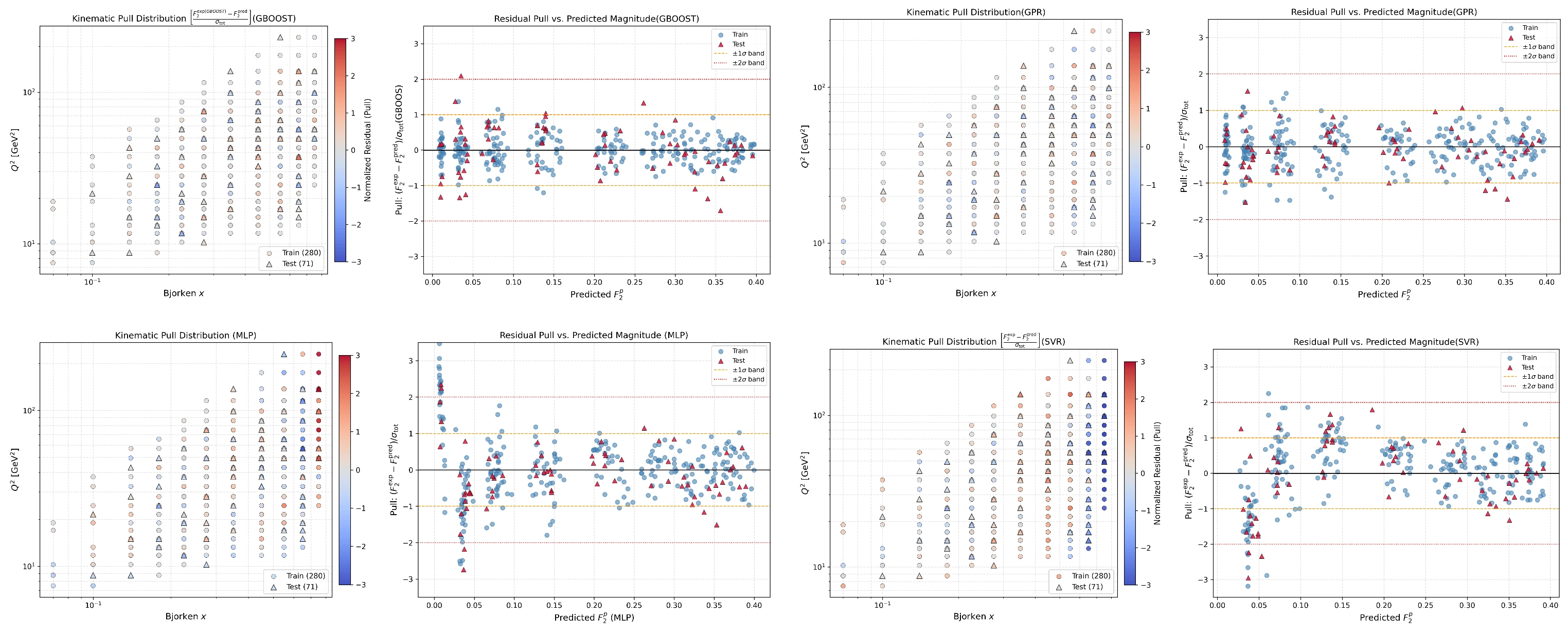}
		\caption{Signed pulls in the $(x,Q^2)$ plane and as a function
			of the predicted $F_2^p$ for the four regressors. Where both
			partitions are displayed, the marker legend identifies the
			held-out points used to assess predictive performance.}
		\label{fig:combined_diagnostics}
	\end{figure*}
	
	\paragraph{Kinematic pull maps.}
	Figure~\ref{fig:combined_diagnostics} restores the kinematic
	information that is lost in the pull histograms. At fixed $x$,
	a run of test pulls with the same sign indicates a local tendency
	to overpredict or underpredict within the sampled interval. A
	systematic change in sign with $Q^2$ within a bin can motivate
	closer inspection of the fitted scale dependence. Such patterns
	need to be read alongside Fig.~\ref{fig:combined_coverage},
	especially where only a few test points are available. In the
	GBoost diagnostic, both training and test residuals are plotted,
	and the color scale is bounded at $\pm3$. The test markers
	provide the relevant evidence for generalization, while colors
	at the limits give only the sign and a lower bound on the
	magnitude of saturated pulls.
	
	\paragraph{Pulls versus predicted $F_2^p$.}
	The magnitude panels help distinguish changes in the center of
	the pulls from changes in their spread. A displacement from
	zero over part of the horizontal range points to signed
	prediction error in that range. A change in spread may reflect
	variation in the absolute residuals, in the experimental
	uncertainties, or in both. Since $F_2^p$ depends on both $x$ and
	$Q^2$, a feature in this projection should be traced back to the
	kinematic map before it is assigned to an $x$ region. The small
	global pull RMS of GPR and GBoost leaves room for local
	deviations, and the near-unit RMS of MLP leaves room for local
	changes in spread. For SVR, the map and magnitude panels are
	particularly relevant because its large mean squared pull can
	arise from a few large contributions or from more widespread
	moderate deviations. Assessing the effect of the SVR kernel,
	regularization, and $\varepsilon$ tolerance would require a
	separate sensitivity study.
	
	\section{Kinematic Dependence and Scaling Violations}
	\label{sec5}
	
	\subsection{Fixed-$x$ Dependence on $Q^2$}
	
	\begin{figure*}[tbp]
		\centering
		\includegraphics[width=0.96\textwidth]{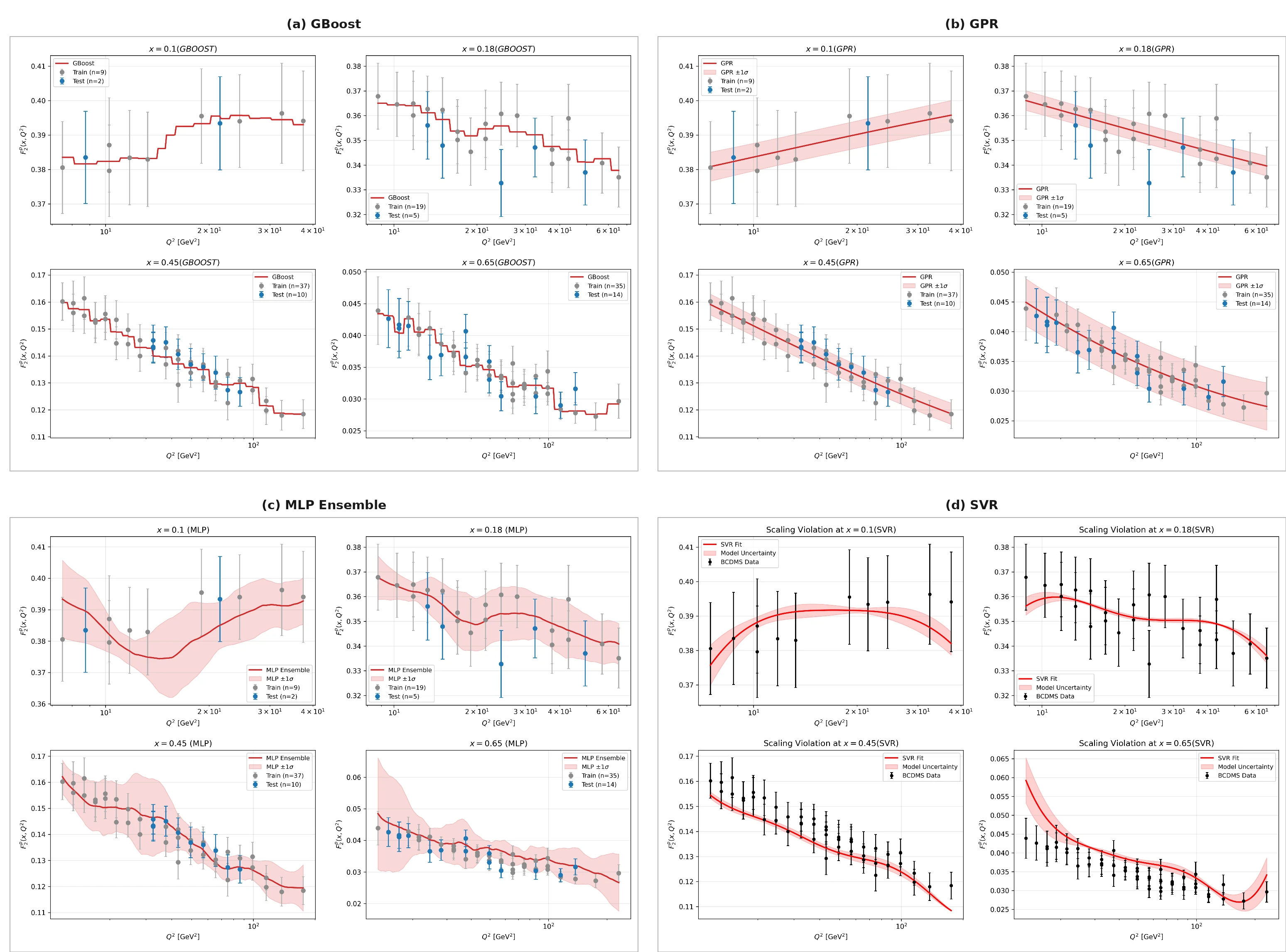}
		\caption{Proton structure function $F_2^p$ as a function of
			$Q^2$ in selected Bjorken-$x$ bins. The model panels are
			(a) GBoost, (b) GPR, (c) MLP ensemble, and (d) SVR.
			Experimental error bars indicate the reported pointwise
			uncertainties.}
		\label{fig:combined_f2_q2}
	\end{figure*}
	
	Figure~\ref{fig:combined_f2_q2} shows how each prediction changes
	with $Q^2$ while $x$ is held fixed. These projections allow a
	comparison at the original $F_2^p$ scale. Within a bin, the
	data constrain both the overall level of the curve and its
	variation across the measured $Q^2$ interval. Agreement with a
	held-out point constrains the predicted value at that coordinate.
	The shape between measurements is more dependent on the model,
	particularly near the ends of the interval.
	
	The Mat\'ern kernel of GPR ($\nu = 5/2$) yields a twice mean-square differentiable, smooth posterior mean, so its local logarithmic slope can be evaluated analytically. In GBoost, the ensemble average retains the piecewise-constant
	structure of the individual tree predictors. Joining predictions
	on a dense plotting grid can make its jumps look like short
	sloping segments. The underlying derivative is zero between
	splits and undefined at a jump, even when the predictions
	follow the overall trend across the bin. For MLP and SVR, the
	fixed-$x$ panels are useful for examining how the fitted curves
	connect the measurements. Whether local curvature is supported
	by the data depends on the spacing and precision of the
	measurements in that bin. The test-set metrics alone do not rank
	the accuracy of the inferred slopes.
	
	\subsection{Waterfall View of Scaling Violations}
	
	\begin{figure*}[tbp]
		\centering
		\includegraphics[width=0.96\textwidth]{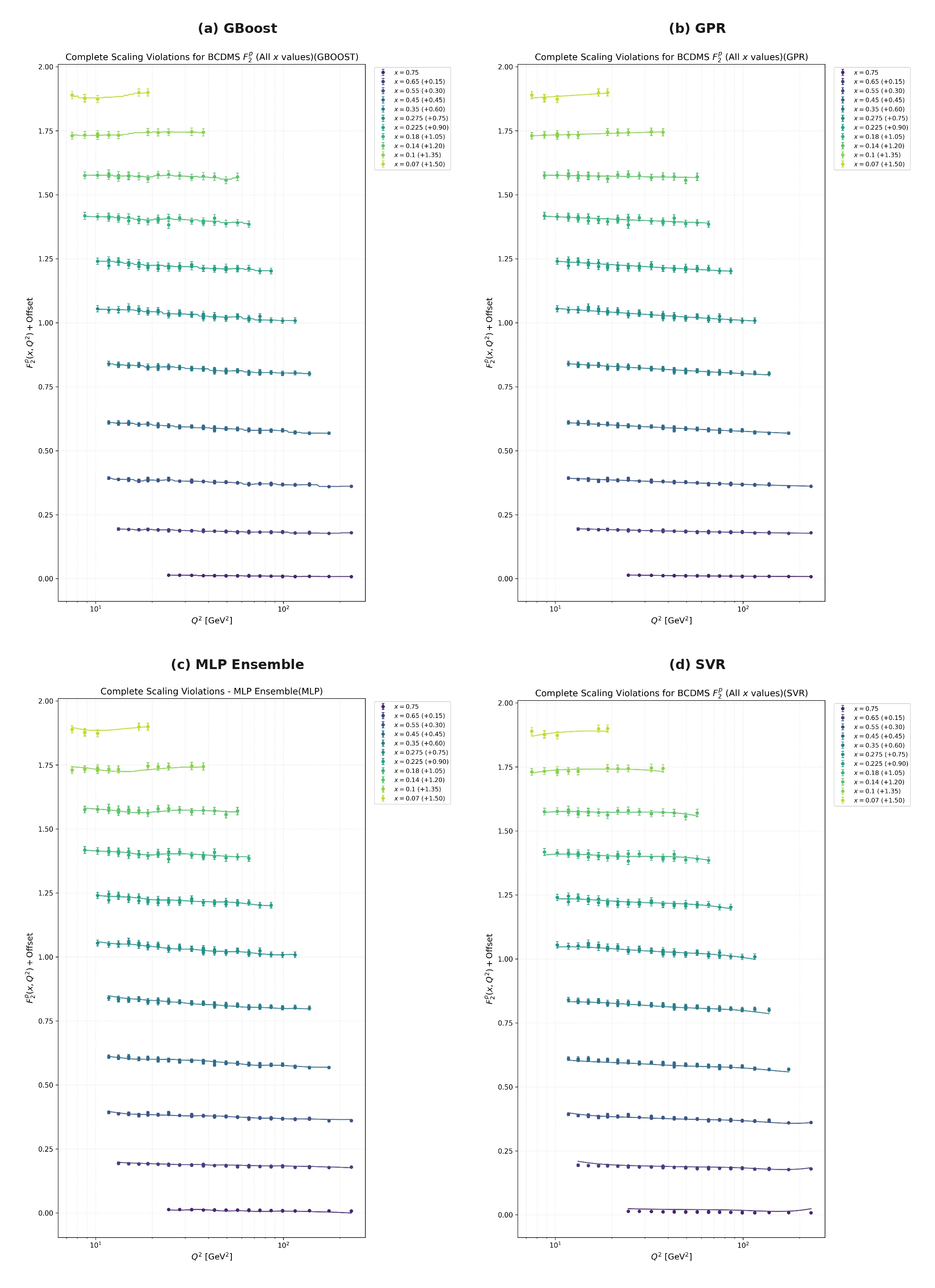}
		\caption{Waterfall view of $F_2^p$ versus $Q^2$ across the
			measured Bjorken-$x$ bins for (a) GBoost, (b) GPR,
			(c) MLP ensemble, and (d) SVR. A constant vertical offset
			is applied to the measurements and predictions in each bin
			to separate the curves visually.}
		\label{fig:combined_waterfall}
	\end{figure*}
	
	The offsets in Fig.~\ref{fig:combined_waterfall} preserve the
	rise or fall of each curve within its $x$ bin. The relative
	vertical positions of different bins include the display
	offsets. The physical comparison therefore follows each curve
	along the logarithmic $Q^2$ axis and uses the measured interval
	of that bin. The waterfall makes it possible to track how the
	sign and apparent strength of the scale dependence vary across
	$x$, including bins outside the selected projections of
	Fig.~\ref{fig:combined_f2_q2}.
	
	Toward the lower end of the measured $x$ range, the data tend
	to show an increase of $F_2^p$ with $Q^2$, whereas a decrease
	is generally seen at larger $x$. This pattern is qualitatively
	consistent with perturbative QCD evolution. Gluon splitting
	contributes to the growth of sea-quark distributions at smaller
	$x$, while quark radiation redistributes momentum toward lower
	$x$ and tends to reduce the structure function at larger $x$.
	The interpretation applies over the $Q^2$ interval sampled in
	each bin. Where the measured variation is small compared with
	the experimental errors, the sign of a local derivative can be
	sensitive to the interpolation and to the chosen interval.
	
	Across the four model panels, the relevant comparison is whether
	each curve follows the direction of the measured variation over
	the interval available in that bin. GPR permits a direct estimate
	of a local derivative from its smooth mean. GBoost is more
	naturally compared through changes in $F_2^p$ over a finite
	$Q^2$ interval. For the MLP ensemble and SVR, agreement with the
	measured change over an interval is a stronger visual check
	than smoothness alone. Quantitative comparisons with DGLAP
	predictions would require slope estimates with propagated
	uncertainties and a theory calculation evaluated over the
	corresponding kinematics.
	
	\subsection{Interpretation of Predictive Uncertainties}
	
	The GPR posterior variance for the latent structure function is conditional on the adopted kernel, its fitted hyperparameters, and the observation-noise model. Predicting a new measurement also requires its observation uncertainty. In the GBoost code, the ensemble standard deviation measures the spread of the
	member predictions obtained under different random seeds and stochastic subsampling. Its interpretation is the variation across this ensemble. Coverage of an interval based on that spread requires empirical assessment. The experimental-error pulls in Sec.~\ref{sec4} quantify residuals relative to the reported measurement errors and do not include either model uncertainty estimate.
	
	\FloatBarrier
	\section{Conclusion}
	\label{sec6}
	We compared four machine-learning regressors for the direct reconstruction of the proton structure function $F_2^p(x,Q^2)$ from BCDMS measurements. The coordinate-grouped split allowed us to compare all four models at the same 71 held-out measurements while keeping identical kinematic coordinates in a single partition. All models achieved $R^2>0.997$, but the residuals expressed in units of the experimental uncertainty
	showed a wider separation between the models.
	GPR gave the lowest MAE ($0.0032$), RMSE ($0.0050$), and mean squared pull ($0.3572$) on this split. GBoost and MLP gave similar absolute prediction errors, with a lower MAE for GBoost and a slightly lower RMSE for MLP. The MLP pull RMS was closest to one, while SVR had the largest mean squared
	pull ($5.3241$) and a negative mean pull. These results show why both the absolute size of the errors and their size relative to the experimental uncertainties matter in a comparison of $F_2^p$ regressors.
	
	The fixed-$x$ projections recover the broad change in the $Q^2$ dependence from the lower to the higher $x$ bins. Among the models studied, GPR combines the lowest test errors with a smooth representation that can be differentiated to study this change. The present results support its use as an interpolator within the BCDMS coverage. A useful next step would be to assess the stability of the inferred slopes under repeated coordinate-grouped splits and to compare them with perturbative-QCD predictions over the same kinematic intervals.
	Where the experimental information is available, incorporating correlated systematics would also improve the interpretation of the residuals and their uncertainties.
	
	\section*{Data and Code Availability}
	All data and source codes used in this work are publicly available at: 
	\url{https://github.com/atashbart/MachinlearningF2p}

\end{document}